\documentclass[letterpaper,journal]{IEEEtran}
\usepackage{amsmath,amsfonts}
\usepackage{algorithmic}
\usepackage{array}
\usepackage[caption=false,font=normalsize,labelfont=sf,textfont=sf]{subfig}
\usepackage{textcomp}
\usepackage{stfloats}
\usepackage{url}
\usepackage{verbatim}
\usepackage{graphicx}
\def\BibTeX{{\rm B\kern-.05em{\sc i\kern-.025em b}\kern-.08em
		T\kern-.1667em\lower.7ex\hbox{E}\kern-.125emX}}
\usepackage{balance}
\usepackage{orcidlink}
\hypersetup{hidelinks,
  pdftitle={QEdgeChainDB: Efficient Post-Quantum Edge Ledgers for Resilient IoT Telemetry Through Signed Batching and Asynchronous Finalization},
  pdfauthor={Kabeh Mohsenzadegan, Vahid Tavakkoli, Kyandoghere Kyamakya},
  pdfsubject={Research preprint}}
\begin{document}
	\title{QEdgeChainDB: Efficient Post-Quantum Edge Ledgers for Resilient IoT Telemetry Through Signed Batching and Asynchronous Finalization}
	\author{
		Kabeh Mohsenzadegan\,\orcidlink{0000-0002-6015-1703},
		Vahid Tavakkoli\,\orcidlink{0000-0003-0372-9983},
		and Kyandoghere Kyamakya\,\orcidlink{0000-0003-0773-9476}
		\thanks{The authors are with the Institute of
			Smart Systems Technologies, University of
			Klagenfurt, 9020 Klagenfurt, Austria.}%
		\thanks{Preprint, December 2026. This manuscript has not been peer reviewed. It extends the earlier EdgeChainDB study presented at IEEE CloudCom 2026 (doi: 10.1109/CloudCom71355.2026.00074).}%
	}
	
	\maketitle
	\begin{abstract}
		Long-lived Internet of Things (IoT) telemetry requires verifiable retention and recovery despite intermittent connectivity. Post-quantum signatures increase ledger overhead, while synchronous quorum finalization can delay recovery. QEdgeChainDB extends a continuity-aware edge ledger with standardized ML-DSA-65 signatures, SHA-384 commitments, single-device signed record envelopes, authenticated encryption, and decoupled laboratory quorum finalization. On a commodity 16-logical-CPU host, 180 concurrent HTTP trials finalized 187,200 logical records. For 20 devices with encrypted storage, 32-record envelopes increased median paired throughput by 17.37 times relative to individual signing and reduced signature bytes per record by 95.83\%. On the same host and screening design as the classical predecessor (180/180 passes), the initial post-quantum Docker campaign passed 179/180 runs; all three targeted repetitions of the timed-out configuration passed after reliability changes. A separate 48-run campaign with verified IPv4 kernel drop rules at configured probabilities up to 10\% finalized all 48,000 events. These findings support signature amortization and durable acceptance as complementary mechanisms for resilient post-quantum telemetry. The evaluated quorum authorities are co-located; distributed Byzantine fault tolerance, realized packet-loss rates, and independent security assurance remain outside the established claims.
	\end{abstract}
	\begin{IEEEkeywords}
		Internet of Things, edge computing, post-quantum cryptography, ML-DSA, signed telemetry, tamper-evident storage, fault recovery, batching.
	\end{IEEEkeywords}
	
	\section{Introduction}
	\IEEEPARstart{E}{dge} telemetry supports industrial monitoring, smart infrastructure, and distributed sensing in environments where connectivity to a central service cannot be assumed. The edge-computing model identifies intermittent connectivity, time sensitivity, and local data management as central design constraints \cite{edge}. Blockchain-assisted edge architectures address provenance and trust, but their storage and coordination costs remain substantial \cite{xue,nguyen,sun}. A practical ledger must preserve device-origin evidence during outages and provide a verifiable history after reconnection, rather than merely demonstrate high throughput under uninterrupted connectivity.
	
	Large-scale quantum computation threatens discrete-logarithm signatures through Shor's algorithm \cite{shor}, challenging long-lived ledger authenticity \cite{yang}. NIST's signature and key-establishment standards enable migration \cite{fips204,fips203,fips205}, but larger signatures, certificates, and transfers compete with telemetry processing. The cost is particularly significant for constrained IoT devices \cite{chawla,alomari,hanna,halak,sakk}. Primitive substitution alone can therefore degrade continuity.
	
	EdgeChainDB \cite{upstream} established a classical architecture with a persistent outbox, Ed25519 device micro-chains, Merkle-rooted blocks, and threshold-signed finality. QEdgeChainDB \cite{software} extends that architecture beyond a cryptographic substitution: the classical per-event signature and SHA-256 profile becomes an ML-DSA-65/SHA-384 envelope protocol, with authenticated storage, identity lifecycle controls, and decoupled finalization. The research question is whether standardized post-quantum signatures can be integrated into this edge-ledger model while preserving source completeness and making signature overhead tractable during outage recovery. The design separates record-envelope batching from quorum-block batching and durable receipts from quorum finality. The contributions are:
	\begin{itemize}
		\item A versioned ML-DSA-65/SHA-384 ledger that binds ordered record envelopes to source identities and device continuity, supplemented by authenticated persistence and externally anchored identity lifecycle records.
		\item A single-device signature-amortization mechanism and a decoupled ingestion/finalization path that retains explicit quorum completion. The design preserves a persisted proposal across process interruption and limits retry amplification.
		\item A multi-level experimental evaluation with controlled cryptographic and storage ablations, concurrent HTTP crash tests, container-based scalability, a targeted timeout regression, and verified kernel-level IPv4 fault injection. The evaluation includes the archived same-host classical screening results, retains unsuccessful runs, and separates historical observations from controlled ablations and corrected implementations.
	\end{itemize}
	The novelty is evidence-preserving recovery with signature amortization, not a new cryptographic primitive or distributed consensus protocol.
	
	\section{Related Work and Research Gap}
	\subsection{IoT ledgers and verifiable storage}
	Scalable IoT ledgers distribute validation and storage across cloud, fog, and edge resources \cite{liu}. COSIER and LoRaWAN-oriented lightweight ledgers address constrained processing and traceability \cite{cosier,garcia}. TimeChain commits batches while retaining time-series data off chain \cite{timechain}; GlassDB provides verifiable transaction histories \cite{glass}. Public integrity verification and encrypted healthcare storage address complementary trust and confidentiality objectives \cite{lin,mohanta}. QEdgeChainDB differs in authenticating a device's continuity chain before reconnection and checking reconciliation against source-generated checkpoints.
	
	\subsection{Post-quantum integration}
	Industrial IoT migration and authentication studies identify resource overhead as a central challenge \cite{mishra,ponnuru}. Quantum-safe blockchain and consensus surveys map the design space \cite{wicaksana,gomes}, including specialized multi-signature and aggregate constructions \cite{buser}. Hardware acceleration, constrained-device benchmarks, and TLS measurements underscore platform-specific costs \cite{karl,fitz,lucaciu,sos}. QEdgeChainDB instead uses ordinary standardized signatures over ordered record envelopes and measures ledger-level costs rather than extrapolating from primitive timings.
	
	\subsection{Consensus and fault recovery}
	PBFT and HotStuff provide foundations for replicated consensus \cite{pbft,hotstuff}. Narwhal/Tusk and Bullshark use DAG-based dissemination and agreement \cite{narwhal,bullshark}; Jolteon, Ditto, and Fast-HotStuff address adverse network conditions \cite{jolteon,fast}. Autobahn separates dissemination and consensus \cite{autobahn}. These protocols have distinct assumptions \cite{bftsurvey}. The present system targets edge-local persistence and quorum certification, not a competing distributed consensus protocol. Delay-tolerant networking \cite{bundle} motivates disconnected persistence but does not itself establish cryptographic completeness.
	
	\section{System Model and Security Objectives}
	\subsection{Roles, trust, and threat model}
	Let $D$ denote enrolled devices, $G$ an edge gateway, $A$ the active authority set, and $q$ the required number of distinct valid authority signatures. Each device owns a signing key and a persistent outbox. The gateway maintains an SQLite ledger and verifies the device identity, signature, sequence, and predecessor commitment before inserting an envelope. Authorities certify blocks. A verifier may obtain a block, a membership proof, and a trusted checkpoint. The authenticated deployment profile additionally uses a pinned enrollment root, separate bearer credentials, encrypted payload fields, and externally retained witness anchors. The laboratory profiles deliberately use isolated networking and co-located authority keys; their purpose is experimental control, not adversarial separation of the authorities.
	
	The adversary may drop, duplicate, delay, or reorder network messages and may attempt to alter or replay stored records. An interrupted process can restart with the same persistent state. Signature security assumes the underlying ML-DSA implementation and protected keys; hash binding assumes collision and second-preimage resistance. A compromised sensor can produce authenticated false readings, and a compromised signing key can authorize new malicious records. A complete rollback to a valid older prefix is detectable only when an independently trusted, more recent anchor or source checkpoint is available. Denial of service, side channels, physical power loss, destruction of all copies, and compromise of a quorum or its trust roots are not ruled out. The system does not promise global event-time order or exactly-once observation of physical phenomena.
	
	\subsection{Acceptance and finalization semantics}
	Acceptance denotes a persistent envelope commit and hash-matched receipt; finalization denotes certification of its enclosing block. Delivery completes when every source envelope is acknowledged; finalization additionally requires no pending events or proposals. Retrying an accepted hash is idempotent. These semantics concern the tested process-crash persistence model, not distributed agreement or physical power-loss durability.
	
	\begin{figure*}[!t]
		\centering
		\includegraphics[width=\textwidth]{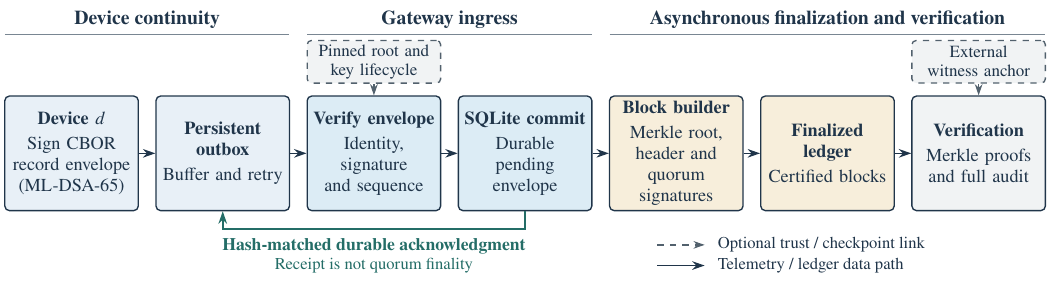}
		\caption{QEdgeChainDB data path. The ingress transaction and hash-matched receipt are distinct from the block-building and quorum-certification path. Dashed links denote optional trust and checkpoint mechanisms; the tested laboratory authorities are co-located.}
		\label{fig:arch}
	\end{figure*}
	
	\section{QEdgeChainDB Design}
	\subsection{Versioned signed telemetry}
	The classical predecessor uses Ed25519 \cite{eddsa}; QEdgeChainDB selects ML-DSA-65, with 1,952-byte public keys and 3,309-byte signatures \cite{fips204}, and SHA-384 \cite{sha}. Let $C(\cdot)$ be the deterministic CBOR encoding \cite{cbor}, $H$ be SHA-384, and $\Vert$ denote concatenation. For the $i$th envelope of device $d$, the unsigned map contains protocol version $v=2$, device identifier $d$, sequence $i$, device time $t_i$, event type $\tau_i$, payload $P_i$, and preceding envelope hash $h_{d,i-1}$. The device computes
	\begin{align}
		m_{d,i}&=C(v,d,i,t_i,\tau_i,P_i,h_{d,i-1}),\label{eq:message}\\
		\sigma_{d,i}&=\operatorname{Sign}_{sk_d}(m_{d,i};\mathcal{C}),\\
		h_{d,i}&=H(\mathcal{D}_e\Vert m_{d,i}\Vert\sigma_{d,i}),\label{eq:event}
	\end{align}
	where $\mathcal{C}$ is the fixed signing context and $\mathcal{D}_e$ the versioned event-hash domain. Here $C$ denotes canonical map serialization, not positional tuple encoding; $h_{d,0}$ is a 48-byte zero value. Float values and unsupported protocol encodings are rejected, and there is no legacy Ed25519 verification fallback in the v2 profile. Key identifiers use a domain-separated digest of the complete public key. An authenticated envelope cannot be changed without invalidating its signature or commitment. A sequence gap or mismatching predecessor is rejected on insertion. The database transaction updates the accepted envelope and the device checkpoint together; exact retry of a known hash does not append another event.
	
	\subsection{Single-device signed record batching}
	For a device with $N_d$ logical records, a batch payload contains an ordered list of $b_i$ records. Each record contains its type, device timestamp, and payload. The envelope signs the entire list, not a set of independently signed messages. The implementation permits $1\leq b_i\leq128$ with a 60,000-byte canonical batch-payload bound and an explicit reserved batch event type. If $B$ is a fixed maximum batch size, ignoring the byte limit, the ideal minimum number of signatures is
	\begin{equation}
		E=\sum_{d\in D}\left\lceil N_d/B\right\rceil,\quad
		S=3309E,\quad s=S/\sum_d N_d.\label{eq:amort}
	\end{equation}
	Here $S$ counts only device signature bytes in the ideal filling model. Authority signatures, framing, hashes, keys, retries, and transport headers are separate costs. With full batches, $s=3309/B$; a partially filled final envelope increases the average. For $N_d=120$ and $B=32$, four ideal envelopes yield 110.3 bytes/record; the HTTP workload instead uses five due to phased generation, yielding 137.875 bytes/record. Compared with 64-byte Ed25519 signatures per record, full ML-DSA-65 envelopes reach device-signature byte parity at $B\geq52$ (51.70 bytes at $B=64$). This analytical threshold excludes authority signatures, transport, and partial batches; actual envelope counts determine measured savings.
	
	Larger batches reduce cryptographic work and database rows but can add queue residence time and increase the retry unit. An adaptive reference policy maintains an exponentially weighted interarrival estimate $\hat g$ and chooses a target $B^*=\min(B_{\max},\max(1,\lfloor0.75T/\hat g\rfloor+1))$ for deadline $T$. A timer flushes a partial batch by the oldest record's deadline; size, byte-limit, and critical-record triggers may flush earlier. This policy is evaluated with a virtual clock, not represented as a live device scheduler. The deadline bounds the modeled queue delay, not actual network or finalization delay.
	
	\subsection{Quorum commitments and verification}
	The block builder selects at most $K$ pending envelopes, computes a Merkle root over the ordered event hashes, and constructs a header containing height, previous block hash, creation time, root, count, proposer, authority-set digest, policy digest, threshold, and version. Leaf and internal-node hashing use different prefixes, with duplication of the last node at odd-width levels. The construction follows the general idea of transparency proofs \cite{ct} but has its own wire format. With header $U_j$ and block domain $\mathcal{D}_b$,
	\begin{equation}
		r_j=\operatorname{Merkle}(h_1,\ldots,h_k),\quad
		z_j=H(\mathcal{D}_b\Vert C(U_j)).\label{eq:block}
	\end{equation}
	A block is finalized when at least $q$ distinct snapshot-authority signatures on $z_j$ verify and its predecessor is finalized. For $k$ leaves a membership proof uses at most $\lceil\log_2 k\rceil$ sibling hashes (48 bytes each before encoding and side flags). A verifier must bind the proof to an authenticated header and trusted chain tip; a proof against an arbitrary root does not establish historical completeness. Full verification reconstructs source chains, block hashes, Merkle roots, membership snapshots, signature validity, and finalized flags.
	
	For fixed $n=3f+1$ and $q=2f+1$, two quorums intersect in at least $2q-n=f+1$ members. If at most $f$ are Byzantine and honest members never sign incompatible decisions at the same slot, conflicting certificates are impossible. This is a conditional intersection argument, not a proof of the implemented gateway's distributed consensus. Some screening configurations use smaller threshold sets and do not satisfy these assumptions. The separate reference BFT engine implements signed prepare, commit, and view-change messages with durable vote state; its local fault schedules do not exercise a live distributed network or establish liveness.
	
	\subsection{Asynchronous recovery and retry control}
	The historical gateway attempted automatic block sealing on the HTTP ingestion path. For a small block size, high concurrency increases lock and signature contention; timeouts can trigger repeated enrollment and retry, compounding the backlog. The corrected laboratory gateway uses one serialized finalizer shared by both API listeners. Ingress validates and persists the envelope, acknowledges its hash, and leaves pending work for the finalizer. A persisted incomplete proposal is verified and resumed at its original height instead of constructing a competing block. The experiment runner waits for full blocks to drain and explicitly seals the remaining partial block after all workers finish. Neither an unfinalized receipt nor a finalizer error can satisfy the acceptance oracle.
	
	The worker retains confirmed enrollment across transient failures, distinguishes retryable HTTP errors from permanent rejection, and applies bounded exponential backoff with independent jitter. At failure count $k\geq1$, the upper delay is $u_k=\min(5,0.25\cdot2^{\min(k-1,5)})$ seconds, with a uniform draw on $[u_k/2,u_k]$. The request timeout changes from 5 to 30 s; the targeted workload retains the original 3,600-s campaign deadline. Separating client wait time from finalization can improve progress under contention even if total finalization throughput is not improved. A backlog can grow if the sustained arrival rate exceeds finalizer capacity; practical deployments need bounded admission control and explicit finality monitoring.
	
	\subsection{Confidentiality and identity lifecycle}
	The encrypted profile uses AES-256 \cite{aes} in GCM mode \cite{gcm} with fresh nonces and associated data binding the event hash and protected column. Payload and unsigned-event CBOR fields are encrypted, as are configured device outboxes; metadata, indexes, logs, and auxiliary state are not necessarily encrypted. Full live-volume protection needs separate deployment controls. Keys are separated by role following established key-management principles \cite{keymgmt}. Pinned root certificates authorize device public keys and generations; possession proofs prevent enrollment of an unowned key. Rotation retains historical keys for earlier envelopes, while signed revocation denies subsequent use. An append-only lifecycle journal and signed external checkpoints enable verification against rollback of a previously anchored prefix. These mechanisms require independent retention and protection of the trust root and witness state.
	
	The non-laboratory configuration supports scoped credentials, an independent signer socket, and a hybrid key-establishment TLS~1.3 proxy \cite{tls,fips203}; the system's configured TLS laboratory check is separate from the HTTP workload. A local signer interface is not hardware attestation, which has its own trust and evidence architecture \cite{rats}. Thus, the experimental encrypted profile is not a claim that the entire deployed system is quantum-secure. Fig.~\ref{fig:arch} summarizes the main boundaries.
	
	\section{Experimental Methodology}
	\subsection{Research questions and platform}
	The evaluation addresses four questions: (RQ1) what is the cost of the standardized signature migration at the primitive level? (RQ2) how do envelope batching and encrypted persistence affect storage, throughput, and recovery? (RQ3) does the ledger preserve source completeness under interruption and configured network faults? (RQ4) do the local security and reference-policy checks behave as expected under targeted attacks and fault schedules? The classical and post-quantum campaigns were conducted on the same physical host, as confirmed by the authors. The archived post-quantum host manifest records Windows NT 10.0.26300, Docker 28.5.2, and 16 logical CPUs. The initial benchmark runtime reports Python 3.12.12, cryptography 50.0.2, SQLite 3.46.1, and WSL2 Linux 5.15.167.4. The archives do not identify the CPU model or full memory configuration. The devices are containerized or concurrent software clients, not physical microcontrollers. The complete historical manifest flags a modified tracked working tree, and the later campaign archives lack a complete host source snapshot; the revision-specific numerical results are consequently reported as archived observations rather than as an exact clean-tag reproduction.
	
	\begin{table*}[!t]
		\caption{Historical classical comparator and post-quantum system campaigns. Counts exclude unverified events from failed runs; HTTP counts are logical records. The classical comparator is excluded from the post-quantum total; -- indicates an unavailable proof count.}
		\label{tab:campaigns}
		\centering\footnotesize
		\begin{tabular}{lrrrrl}
			\hline
			Campaign & Runs & Pass & Records/events & Proofs & Fault semantics \\
			\hline
			Classical EdgeChainDB \cite{upstream} & 180 & 180 & 499,950 & -- & Startup outage; application fallback \\
			\hline
			PQ HTTP & 180 & 180 & 187,200 & 3,120 & 90 crash trials; deliberate retries \\
			Initial PQ Docker & 180 & 179 & 489,950 & 12,228 & Startup outage; application fallback \\
			Timeout regression & 3 & 3 & 30,000 & 450 & 300-s outage; 1\% application loss \\
			Strict netem & 48 & 12 & 12,000 & 450 & 36 setup failures; controls passed \\
			IPv4 iptables & 48 & 48 & 48,000 & 1,800 & Outage; verified IPv4 drop rules \\
			\hline
			Post-quantum total & 459 & 422 & 767,150 & 18,048 & Distinct campaigns; not i.i.d. \\
			\hline
		\end{tabular}
	\end{table*}
	
	\subsection{Controlled studies and workload design}
	The primitive experiment crosses Ed25519 and ML-DSA-44/65/87 with 64- and 256-byte messages, ten independent repetitions per condition, and 250 measured operations per repetition after warmup. The 180-run ledger microbenchmark holds 256 logical records per run constant, crosses encryption on/off, payload sizes of 64/256 bytes (random bytes represented in the workload), and feasible batch limits from $\{1,4,16,64,128\}$. The latter are constrained by the canonical byte limit. A single authority and 32 envelopes per block isolate ledger processing cost; this is not the Docker quorum experiment. Run order is randomized and seed 2026 is recorded.
	
	The HTTP study is a full factorial of devices $\{1,5,20\}$, envelope sizes $\{1,8,32\}$, encryption on/off, and process-crash/control, with five independent repetitions (180 runs). Each device generates 120 records, with a three-of-four co-located quorum and 16-envelope blocks. A separate Uvicorn process is killed after verifying the initially accepted count; clients continue signing offline, reload their persistent queues and retry an intentionally unacknowledged envelope upon restart. The expected retry is one per device in crash conditions. The source oracle compares the complete logical payload sequence against the recovered ledger and checks counts, tips and selected inclusion proofs. The crash concerns the gateway process, not device-process or physical power failure.
	
	The initial Docker campaign uses the same balanced screening design as the published classical study: 60 configurations repeated three times, with device counts $\{1,5,20,50,100\}$, total events $\{10,100,1000,10000\}$, block sizes $\{1,16,64,256,1024\}$, quorum configurations $1/1,2/3,3/4,5/7$, loss settings $\{0,1,5,10\}\%$, and startup outages $\{5,30,300\}$ s. The design covers 60 of 4,800 possible configurations with three repetitions and 499,950 nominal events per campaign. The classical archive (EdgeChainDB v0.8.3, 2 August 2026) confirms the factor levels, run counts, and 3,600-s timeout \cite{upstream}. Both historical studies used application-level fallback for positive-loss workloads. The same host and screening design reduce hardware and workload confounding, but only aggregate classical statistics are available here; exact run-level pairing, software equivalence, and identical timing boundaries cannot be established. Thus, completion is compared descriptively, while the controlled primitive study isolates signature costs.
	
	\subsection{Follow-up network and timeout protocols}
	The failed Docker configuration is repeated three times with the corrected ingestion path: 50 devices, 10,000 total events, block size one, three-of-four quorum, 1\% application loss, and 300-s startup outage. The timeout remains 3,600 s, now requiring both delivery and finalization. The separate network campaign crosses 5/20 devices, 1,000 total events, 16-envelope blocks, three-of-four quorum, 0/1/5/10\% configured loss, and 5/30-s startup outage, with three repetitions per condition. In the first strict network attempt, the Linux traffic-control queue discipline failed to initialize in the Docker Desktop environment. The alternative backend inserts and checks a random IPv4 OUTPUT drop rule on the isolated device network interface. A preflight verifies all three nonzero probabilities before workload execution; no application fallback is permitted. The kernel's observed rule probabilities are approximately 0.01, 0.05, and 0.10. These are configured outbound packet-drop probabilities, not measured realized loss rates or independent application-message erasures. TCP may mask losses through retransmission. All 12 zero-loss controls are rerun in the alternative campaign.
	
	\subsection{Metrics and acceptance oracle}
	Throughput is computed per independent run. The HTTP study reports logical records/s and request latency of an envelope. The corrected Docker study reports ingress events/s, delivery recovery after restart, and finalized events/s including the full finalization interval after restart. Block-creation-to-certification latency excludes residence time before block construction and should not be mistaken for sensor-to-finality latency. JSON body bytes count attempted submissions, not full network bytes; allocated SQLite bytes include database overhead. A run passes only when generated, delivered, and finalized counts match, every expected source tip and selected first/middle/last membership proof is verified, all blocks have the expected quorum, and no pending proposals or source outboxes remain. SQLite quick-check and full ledger verification must pass. Run-level medians summarize performance; for at least five repetitions, percentile bootstrap intervals describe variability, not portability. Paired batch ratios use the same repetition, configuration, and workload. Three-repetition tests are descriptive and retain individual outcomes.
	
	\section{Results and Analysis}
	\subsection{RQ1: Cost of post-quantum signatures}
	\begin{table}[!t]
		\caption{64-byte primitive measurements. Ten independent trials per algorithm; median of within-run medians (ms). Key and signature sizes are bytes.}
		\label{tab:crypto}
		\centering\footnotesize
		\begin{tabular}{lrrrr}
			\hline
			Algorithm & Public key & Signature & Sign & Verify\\
			\hline
			Ed25519 & 32 & 64 & 0.0343 & 0.1113\\
			ML-DSA-44 & 1312 & 2420 & 0.5027 & 0.1316\\
			ML-DSA-65 & 1952 & 3309 & 0.8548 & 0.2004\\
			ML-DSA-87 & 2592 & 4627 & 1.0257 & 0.3128\\
			\hline
		\end{tabular}
	\end{table}
	Table~\ref{tab:crypto} shows the tradeoff. Relative to Ed25519, ML-DSA-65 incurs $51.70\times$ larger signatures, approximately $24.9\times$ median signing latency, and $1.80\times$ median verification latency on this host. The bootstrap interval for ML-DSA-65 median signing time is 0.785--0.886 ms; the corresponding verification interval is 0.2001--0.2005 ms. At 256 bytes the median sign/verify times are 0.8594/0.2007 ms, respectively. Over the tested payload sizes, signature size is constant and message length has a smaller observed impact than parameter-set selection. This supports amortizing signatures at the record-envelope boundary. These timings concern the specific software implementation and cannot be generalized to battery-powered sensors or specialized hardware.
	
	\begin{figure*}[!t]
		\centering
		\includegraphics[width=\textwidth]{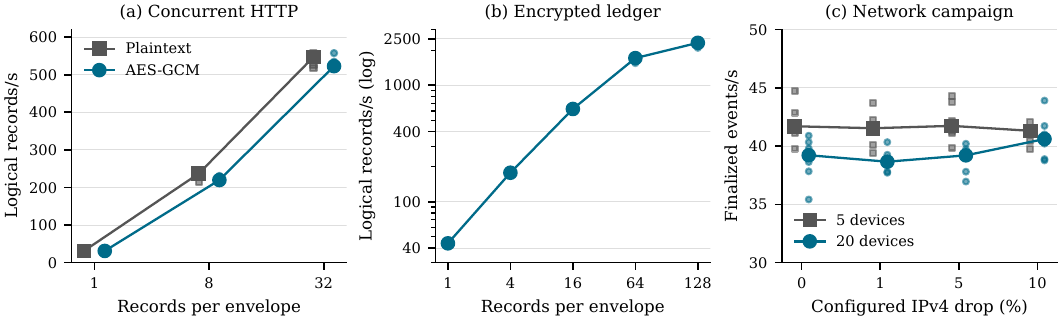}
		\caption{Run-level performance observations (points) and medians (lines). (a) Concurrent HTTP, 20 clients and no crash, five repetitions per condition. (b) Encrypted single-authority ledger microbenchmark, 64-byte payload setting, ten repetitions. (c) Corrected IPv4 packet-drop campaign, six observations per device count and loss setting across two outage durations. Panel (c) has a truncated vertical axis to show variation; no cross-panel throughput comparison is implied.}
		\label{fig:perf}
	\end{figure*}
	
	\subsection{RQ2: Batching and persistence}
	The controlled ledger ablation demonstrates the relationship between signature count and storage work. For encrypted 64-byte workloads, median throughput rises from 43.92 records/s at $B=1$ to 177.35, 625.45, 1709.56, and 2312.11 records/s at $B=4,16,64,128$, respectively (Fig.~\ref{fig:perf}b). At $B=128$ the allocated database falls from 1,261,568 to 204,800 bytes, and full verification time from 407.27 to 12.88 ms. The throughput ratio is approximately $52.6\times$ in this isolated configuration. The 95\% run-level bootstrap intervals for the baseline and largest batch are 43.61--45.12 and 2236.50--2351.16 records/s. The change reflects fewer signatures, fewer ledger rows and block commitments, not merely faster cryptography. Plaintext results at the same sizes are 44.46 and 2353.54 records/s; encryption does not dominate the batched processing cost in this experiment.
	
	\begin{table}[!t]
		\caption{Concurrent encrypted HTTP workload, 20 clients, 120 logical records/client. Median of five repetitions; no-crash performance except recovery row.}
		\label{tab:http}
		\centering\footnotesize
		\begin{tabular}{lrrr}
			\hline
			Metric & $B=1$ & $B=8$ & $B=32$\\
			\hline
			Logical records/s & 31.05 & 219.72 & 522.83\\
			Envelope HTTP p95 (ms) & 1450.57 & 1188.49 & 748.36\\
			Signature bytes/record & 3309.00 & 413.63 & 137.88\\
			Submitted body B/record & 7064.07 & 1024.14 & 440.01\\
			Allocated DB B/record & 5773.65 & 1051.31 & 587.09\\
			Crash recovery (s) & 32.76 & 4.32 & 1.84\\
			\hline
		\end{tabular}
	\end{table}
	The larger HTTP study confirms that batching remains effective under concurrent ingestion and a three-of-four co-located quorum (Table~\ref{tab:http}, Fig.~\ref{fig:perf}a). In the 20-client encrypted no-crash condition the median paired ratio for $B=32$ versus $B=1$ is $17.37\times$ (exploratory percentile bootstrap interval 16.58--17.96). Actual device-signature bytes decrease by 95.83\%, attempted JSON body bytes per record by 93.77\%, and allocated storage per record by 89.83\%. Envelope HTTP p95 falls by approximately 48.4\%, but this is not a record's end-to-end latency. The median paired crash-recovery improvement is $18.67\times$ (16.96--19.63). All 180 HTTP runs finalize 187,200 records in 72,800 envelopes, including 90 crash runs with 780 expected idempotent retries. Peak observed logical throughput is 557.61 records/s. Across the 20-client encrypted-versus-plaintext paired comparison at $B=32$, no-crash throughput changes by a median of $-2.53\%$ (range $-6.37\%$ to $+6.07\%$); five repetitions are insufficient to establish a universal encryption overhead.
	
	\subsection{RQ3: Recovery, scalability, and network resilience}
	Table~\ref{tab:campaigns} contrasts the original classical and post-quantum campaigns. EdgeChainDB v0.8.3 delivered and finalized all 499,950 events in 180/180 runs \cite{upstream}; the initial PQ campaign passed 179/180 (99.44\%), finalizing 489,950 events in verified successful cases. Both completed all 36 runs with 100 devices. The archived classical aggregate medians were 21.12 gateway events/s, 17.74-s delivery recovery, 506.10 serialized request bytes/event, and 1,392.64 allocated database bytes/event (180 runs each). These are historical reference values, not matched PQ speedup denominators. In particular, classical event-to-finality and corrected PQ block-certification latency measure different intervals. One repetition with 50 devices, 10,000 events, block size one, 3/4 quorum, 1\% configured application loss, and a 300-s outage exceeds the 3,600-s worker timeout; 12 workers remain active at the deadline. The other two repetitions finish delivery in 942.65 and 982.86 s. The failure does not establish data corruption or data loss; the archived failed run lacks a successful completeness oracle. The observed retry behavior motivated the reliability changes, but the original failure's causal mechanism is not independently isolated.
	
	\begin{table}[!t]
		\caption{Targeted single-event-block timeout regression. Delivery and finality are explicitly distinct after the correction.}
		\label{tab:regression}
		\centering\footnotesize
		\begin{tabular}{lrrr}
			\hline
			Metric & Rep. 1 & Rep. 2 & Rep. 3\\
			\hline
			Historical delivery (s) & 942.65 & 982.86 & Timeout\\
			Corrected delivery (s) & 181.94 & 174.60 & 186.62\\
			Corrected full finality (s) & 1175.00 & 1187.97 & 1210.84\\
			Finalized events/s & 8.51 & 8.42 & 8.26\\
			Finalized events & 10,000 & 10,000 & 10,000\\
			\hline
		\end{tabular}
	\end{table}
	All three targeted repetitions pass after the changes (Table~\ref{tab:regression}). Delivery recovery is 81--82\% shorter for the two previously successful repetitions, but the corrected gateway completes full finalization in 1175--1211 s. This is at most 33.6\% of the original deadline. The comparison cannot be interpreted as a full-finality speedup: the old synchronous receipt and the corrected asynchronous receipt have different semantics. In fact, the corrected median finalized rate of 8.42 events/s shows that signing and committing each individual block remains a bottleneck. The result establishes completion under the formerly problematic workload, not uniform superiority across all configurations.
	
	The strict netem attempt records 12 passes and 36 initialization failures. These failures precede generation and are not failed ledger integrity tests. After adding verified IPv4 kernel drop rules, all 48 follow-up runs pass, with 600 successful workers, 3,024 finalized blocks, 48,000 finalized events, and 1,800 verified source inclusion proofs. Each of the 450 positive-loss workers reports the requested rule without fallback. No duplicate deliveries or permanent HTTP errors are reported in this campaign. The 4,820 transport errors equal the difference between 5,420 enrollment attempts and 600 successful enrollments, consistent with the deliberate outage; the source records are all acknowledged. Actual packet drop counters and TCP retransmission counts are unavailable, so the equality does not prove that packet drops had no effect.
	
	\begin{table}[!t]
		\caption{IPv4 network fault evaluation: medians of 12 runs per configured loss probability.}
		\label{tab:network}
		\centering\footnotesize
		\begin{tabular}{lrrrr}
			\hline
			Configured drop & 0\% & 1\% & 5\% & 10\%\\
			\hline
			Ingestion events/s & 42.23 & 42.02 & 41.72 & 41.79\\
			Finalized events/s & 40.62 & 39.76 & 40.04 & 41.16\\
			Full finality (s) & 24.62 & 25.15 & 24.98 & 24.30\\
			Block p95 (ms) & 869 & 965 & 735 & 793\\
			Pass count & 12 & 12 & 12 & 12\\
			\hline
		\end{tabular}
	\end{table}
	Table~\ref{tab:network} and Fig.~\ref{fig:perf}c indicate stable median throughput across configured probabilities. At 10\% the median ingestion rate is 1.04\% lower than the zero-loss control; small differences in finalization rate cannot establish a causal benefit of packet loss. Concurrency increases tail latency: median worst-device HTTP p95 increases from 349 ms with five devices to 2332 ms with 20, whereas median finalized throughput decreases from 41.39 to 39.21 events/s. The longest full recovery/finalization interval is 28.23 s. These results establish workload completion at the specified kernel rule settings, with TCP and retry behavior intact, not a measured physical-network error budget.
	
	\subsection{RQ4: Security and adaptive-policy tests}
	The archived security-recovery study contains 160 cases (16 conditions repeated ten times). All expected acceptance/rejection outcomes match, including valid enrollment, replayed enrollment, valid records, idempotent retry, rotation, revocation, stale anchors, ciphertext tampering, and backup tampering. These outcomes provide targeted functional evidence rather than exhaustive attack coverage. The separate reference BFT study has 140 successful local schedules (four or seven members across seven scenarios, ten repetitions), including missing leaders, restart, prepared recovery, unavailable quorum, duplicate votes, and tampered votes. Success includes refusal to decide without quorum. The reference quorum enumeration verifies the expected minimum intersections for $n=4,7,10$; it is not a protocol safety proof or a networked BFT benchmark.
	
	The virtual adaptive policy is evaluated over 150 seeded trials, 2,000 logical records each, across steady, bursty, and sparse arrivals and fixed or adaptive batching. The deadline is 100 ms. Relative to individual signing, median adaptive signature bytes decrease by 86.55\% for steady and 68.20\% for bursty arrivals, with modeled queue p95 of 70 and 94 ms; sparse arrivals use individual envelopes without added queue delay. No deadline violations are observed in the simulated scheduler. Fixed large batches can save more signatures during bursts, at the cost of greater residence time. The policy therefore offers a workload-dependent tradeoff rather than dominance of every fixed choice. Live network scheduling and sensor-to-finality latency remain separate validation targets.
	
	\section{Discussion and Limitations}
	Signature amortization and recovery progress must be optimized together. Equation~\eqref{eq:amort} bounds the ideal device-signature cost, whereas block size determines authority certificates and transactions. The single-event-block regression illustrates the remaining certification bottleneck. A deployment must balance backlog, block construction latency, and finality rather than maximize ingestion alone.
	
	Relative to EdgeChainDB \cite{upstream}, the extension retains continuity and Merkle certification while adding a PQ wire format, signature amortization, authenticated storage, anchored key lifecycle evidence, and decoupled finality. The same-host campaigns show similar completion, not equivalent performance; the three targeted reruns do not replace the original 179/180 outcome. Controlled ablations quantify batching benefits. Run-level classical records and exact historical source diffs are unavailable here. Comparisons with TimeChain, GlassDB, or distributed consensus systems require aligned workloads and trust assumptions.
	
	The main limitations are co-located software authorities, no microcontroller or radio measurements, changed receipt semantics across revisions, and unmeasured realized packet-loss rates. Startup outages differ from the active-transfer process crashes tested separately. The security checks do not replace formal verification, side-channel assessment, or independent audit. The original source modifications and full hardware description are unavailable; the network-backend correction postdates the software DOI release. Exact revision and evidence archiving remains necessary.
	
	\section{Conclusion}
	QEdgeChainDB combines standardized post-quantum signatures, ordered record envelopes, verifiable edge persistence, and separate durable acceptance and quorum finalization. Batching reduces per-record signature and storage overhead; the corrected gateway completes the previously problematic workload within its original deadline, and the IPv4 kernel-rule campaign passes every condition. Future work should measure realized loss and record-to-finality latency, validate independent authorities, and conduct matched classical-ledger and security-assurance studies.
	
	\section*{Data and Software Availability}
	The source code and software release are available at \url{https://github.com/vtavakkoli/QEdgeChainDB} and the software DOI in \cite{software}. The classical comparison uses the archived EdgeChainDB v0.8.3 aggregate JSON/HTML report (2 August 2026) and \cite{upstream}; PQ results use the historical and follow-up campaign archives. The classical summary does not contain individual run records. 
	\section*{Acknowledgment}
	OpenAI ChatGPT assisted with drafting and editing the manuscript text, preparing the architecture and performance figures, and developing parts of the experimental software and analysis scripts. The authors are responsible for the content and conclusions.

\end{document}